\documentclass[aps,prl,reprint,floatfix,superscriptaddress,nobibnotes]{revtex4-2}
\usepackage{amsmath}
\usepackage{graphicx}
\usepackage{xcolor}
\usepackage{comment}
\newcounter{endmattersection}

\newif\ifshowcomments
\showcommentstrue

\begin{document}
\title{Dimensional Crossover in Softly Confined Percolation}

\author{Samy Lakhal}
\email[]{samy.lakhal@cea.fr}
\affiliation{Centre de Statistique et Images (STIM), Mines Paris--PSL, 35 rue Saint-Honoré, 77300 Fontainebleau, France}
\affiliation{CEA, DAM, DIF, F-91297 Arpajon, France}
\affiliation{Université Paris-Saclay, CEA, Laboratoire Matière en Conditions Extrêmes, F-91680 Bruyères-le-Châtel, France}

\author{François Willot}
\email[]{francois.willot@minesparis.psl.eu}
\affiliation{Centre de Statistique et Images (STIM), Mines Paris--PSL, 35 rue Saint-Honoré, 77300 Fontainebleau, France}

\author{Alizée Dubois}
\email[]{alizee.dubois@cea.fr}
\affiliation{CEA, DAM, DIF, F-91297 Arpajon, France}
\affiliation{Université Paris-Saclay, CEA, Laboratoire Matière en Conditions Extrêmes, F-91680 Bruyères-le-Châtel, France}

\begin{abstract}
We investigate continuum percolation of overlapping particles in $d$ dimensions under transverse confinement of width $\sigma$. From the occupation profile at lateral spanning, we derive an emergent transverse length $\xi_d$ whose growth with $\sigma$ is governed by the profile shape. In $(1+1)$-dimensional strips, rare empty transverse cuts restrict dimensional crossover to finite systems. In $(2+1)$-dimensional layers, $\xi_3$ controls the scaling of spanning probabilities across confinement widths when the lateral system size $L$ greatly exceeds $\xi_3$. The largest-cluster mass collapses as a function of $L/\xi_3$, revealing a crossover from three-dimensional to two-dimensional fractal growth. This crossover defines two characteristic masses that organize the cluster-size distributions and their finite-size cutoff.
\end{abstract}

\maketitle
\paragraph{Introduction.---}
Many macroscopic properties of disordered materials depend on the formation of connected pathways through their microstructure.  Examples include electrical conduction in particulate films \cite{Lefferts2018}, stress transmission through granular force chains \cite{KrishnarajNott2020}, and void link-up in ductile fracture \cite{Tonks1994,StrachanCaginGoddard2001}.  Percolation theory provides a geometric framework for understanding how local connections give rise to such system-wide connectivity{ \cite{Isichenko1992}}.  Here we consider continuum percolation, where overlapping objects form clusters that merge as the occupied fraction $\phi$ increases.  %\old{In a homogeneous $d$-dimensional medium, the correlation length diverges with exponent $\nu_d$ as occupation approaches the bulk threshold $\phi_c^d$ \cite{StaufferAharony1994}. Let $L$ be the linear size of a finite system. At the threshold defined by a fixed spanning probability, both the linear extent of the spanning cluster and the correlation length scale as $L$. This gives the finite-size scaling}
{In an infinite homogeneous $d$-dimensional medium, the correlation length diverges with exponent $\nu_d$ as the occupation approaches the bulk percolation threshold $\phi_c^d$ \cite{StaufferAharony1994}. {In a finite homogeneous system of linear size $L$, a threshold defined at fixed spanning probability lies in the regime where the correlation length is of order $L$. This gives the finite-size scaling relation}}
\begin{equation}
\left|\phi_c^d(L)-\phi_c^d\right|
\sim L^{-1/\nu_d}.
\label{eq:homogeneous-finite-size-scaling}
\end{equation}
% \old{Experimental systems often depart from this homogeneous picture because their spatial organization is shaped by external fields, processing, or mechanical loading.   Gravity, external potentials, and wall interactions redistribute colloids \cite{VilladaBalbuena2022}; processing reorganizes conducting fillers in composite films \cite{StarkeJohnstonGrant2007}; and tensile-stress fields or plastic localization concentrate void growth and coalescence within damage zones \cite{zurek1997quantification,roth2018ductile}. When these mechanisms produce transverse localization without a sharply bounded interior, the resulting occupation profile, \(z\mapsto \phi(z)\), defines a situation we call \textit{soft confinement}.  In uniform films, the imposed thickness controls the crossover between three- and two-dimensional universality classes \cite{SottaLong2003,LebovkaMannaTarafdarTeslenko2002}.  Which transverse scale plays this role when the confinement is instead specified by a decaying profile?

% Trap-size scaling and gradient percolation establish how spatial variations set critical correlation scales \cite{CampostriniVicari2009,Nolin2008,GastnerOborny2012}, while continuum connectedness theory accommodates nonuniform densities \cite{CoupetteHartelSchilling2020}.  For a profile localized transversely but extended laterally, these ingredients must be connected to the effective thickness that supports spanning and governs dimensional crossover.}

In experimental systems, spatial inhomogeneities often arise naturally from the physical mechanisms at play. External fields redistribute colloids \cite{VilladaBalbuena2022}, processing reorganizes conducting fillers in composite films \cite{StarkeJohnstonGrant2007}, and mechanical loading localizes void growth and coalescence in damage zones \cite{zurek1997quantification,roth2018ductile}. Approximately Gaussian porosity profiles have, for instance, been measured across spallation zones in aluminum and tantalum \cite{QiEtAl2014,JonesEtAl2018}. We refer to the localization of connectivity by a smoothly varying transverse occupation profile, $z\mapsto\phi(z)$, as \textit{soft confinement}.

In uniform films, the imposed thickness controls the crossover between three- and two-dimensional universality classes \cite{SottaLong2003,LebovkaMannaTarafdarTeslenko2002}, and more general boundary geometries can modify critical correlations \cite{PeschelTurbanIgloi1991}. Under soft confinement, the relevant transverse scale must emerge from the occupation profile itself. Spatial variations are known to generate characteristic critical lengths in trap-size scaling and gradient percolation \cite{CampostriniVicari2009,Nolin2008,GastnerOborny2012}, and nonuniform densities have also been considered in continuum connectedness theory \cite{CoupetteHartelSchilling2020}. Can the occupation profile itself select an effective thickness that controls dimensional crossover?
\begin{figure}[b]
\centering
\includegraphics[width=\columnwidth]{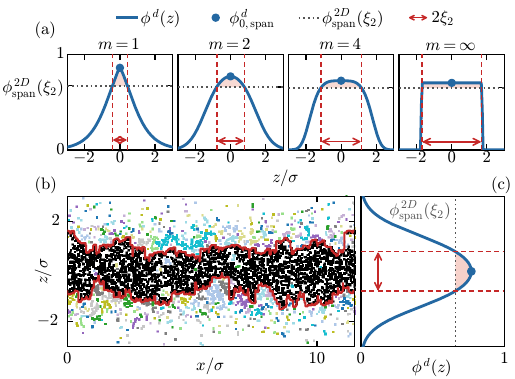}
\caption{Emergent confinement in a finite strip ($d=2$). (a) Occupation profiles at spanning. Dotted lines indicate the fitted reference occupation and red dashed lines delimit the core of width $2\xi_2$. (b) Representative first-spanning cluster and its envelope. (c) Illustration of the core-width construction for Gaussian confinement ($m=2$).}
\label{fig:profile-spanning}
\end{figure}

% \old{In this Letter, we identify this effective thickness with the locally supercritical extent at spanning (Fig.~\ref{fig:profile-spanning}) and show how its scaling depends on the confinement profile.  It governs a mesoscopic crossover in $(1+1)$-dimensional strips and the flow from local three-dimensional to effective two-dimensional criticality in $(2+1)$-dimensional layers; the final coordinate denotes the confined direction.  Spanning thresholds and finite-size observables reveal this flow, while rescaled cluster distributions form a common crossover master curve with a distinct finite-size cutoff.}

In this Letter, we address these questions for overlapping particles under soft transverse confinement. The occupation profile at lateral spanning selects an effective thickness whose scaling depends on the shape of confinement (Fig.~\ref{fig:profile-spanning}). While in $(1+1)$-dimensional strips rare empty transverse cuts restrict dimensional crossover to finite systems, $(2+1)$-dimensional layers exhibit a genuine critical transition. We show that the emergent thickness governs spanning-threshold fluctuations and the crossover between three- and two-dimensional cluster geometry. The resulting characteristic masses further organize cluster-size distributions and their finite-size cutoff.

\paragraph{Model.---}
\label{sec:spanning}
We consider continuum percolation for overlapping particles, in a $d$-dimensional medium with $d-1$ homogeneous lateral directions and a trapping profile of intensity $\lambda(z)$ along the transverse direction. 

\begin{figure}[t]
\centering
\includegraphics[width=\columnwidth]{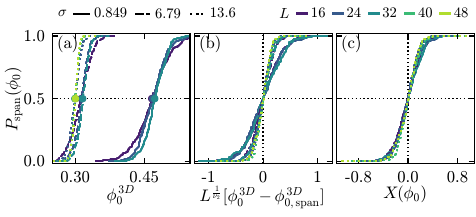}
\caption{Lateral spanning probabilities for Gaussian confinement ($m=2$). (a) Raw curves with medians marked by circles. (b) Centered curves rescaled by $L^{1/\nu_2}$. (c) Collapse using Eq.~\eqref{eq:wrapping-crossover}, i.e. \(X(\phi_0)=\xi_3^{{1}/{\nu_3}}\left(L/(2\xi_3)\right)^{{1}/{\nu_2}}(\phi_0^{3D}-\phi_{0,\mathrm{span}}^{3D})\). Line style identifies $\sigma$, color indicates $L$. Each curve uses 300 realizations.}
\label{fig:wrapping-collapse}
\end{figure}

{In the simulations, each lateral direction is periodic with length $L$, and $z$ is unbounded.} Axis-aligned squares in $d=2$ strips and cubes in $d=3$ layers (or slabs) of widths $a$ are added, following an inhomogeneous Poisson process of stretched exponential intensity
\begin{equation}
\lambda(z)=\lambda_0 f_m(z/\sigma),
\qquad
f_m(u)=\exp[-b_m|u|^m].
\label{eq:center-density}
\end{equation}
Here \(m\) sets the profile shape, and \(b_m=[\Gamma(3/m)/\Gamma(1/m)]^{m/2}\) {makes \(\sigma\) the standard deviation of the center distribution. We use $m=1,2,4$ and the uniform-slab $m\to + \infty$ limit $f_\infty(u)=\Theta(\sqrt{3}-|u|)$.} 

{A particle covers a point at height $z$ if its center lies within half a particle side of that point in each direction. At fixed intensity $\lambda(z)$, the number of particles covering the point is Poisson with mean $\eta_d(z)$. The local occupation fraction is the probability that the point is covered at least once:}
\begin{equation}
\begin{aligned}
\eta_d(z) &= a^{d-1}\int_{z-a/2}^{z+a/2}\lambda(z')\,\mathrm dz',\\
\phi^d(z) &= 1-e^{-\eta_d(z)}.
\end{aligned}
\label{eq:eta-convolution}
\end{equation}
% \textcolor{gray}{The Poisson coverage probability approximation holds for $\sigma\gg a$.}
{These expressions are exact for the Poisson process at fixed intensity. To describe the profile near its peak $\phi_0^d=\phi^d(0)$, we use the leading occupation drop for finite $m$ in the range $a\ll |z|\ll\sigma$:}
\begin{equation}
\phi_0^d-\phi^d(z)
\sim |z/\sigma|^m.
\label{eq:occupation-near-center}
\end{equation}
{The proportionality factor depends on the peak occupation $\phi_0^d$ and the profile exponent $m$. We vary $\lambda_0$ at fixed $(\sigma,m)$ and use $\phi_0^d$ to track the increase in occupation. From here on, lengths are measured in units of the particle side, so $a=1$, without loss of generality.}\\

\paragraph{Lateral spanning in confined percolation.---}
Lateral spanning provides a finite-size criterion for system-wide connectivity.
{The emergence of connected pathways can alter macroscopic properties, although transport and rigidity thresholds may differ from the geometrical percolation threshold \cite{Grimaldi2014,JacobsThorpe1996,LatvaKokkoTimonen2001}. To understand how confinement affects the onset of connectivity, we examine the finite-size evolution and fluctuations of the spanning threshold.}

In our periodic geometry, a cluster spans when it wraps around at least one lateral direction. There is one such direction in strips ($d=2$) and two in layers ($d=3$). For each $(d,\sigma,m,L)$, we estimate $P_{\rm span}$ from the cumulative distribution of peak occupations at first wrapping over $300$ independent realizations. We define $\phi_{0,\mathrm{span}}^d$ by
\begin{equation}
P_{\rm span}\!\left(\phi_{0,\mathrm{span}}^d\right)=1/2.
\label{eq:median-wrapping-occupation}
\end{equation}
Figure~\ref{fig:wrapping-collapse}(a) shows the spanning probabilities in Gaussian layers for different $\sigma$ and $L$. Centering the curves on their medians and rescaling occupation differences by $L^{1/\nu_2}$ collapses different lateral sizes at fixed $\sigma$, as expected for effective two-dimensional criticality, but leaves a confinement dependence. This remaining dependence raises the question of which transverse scale controls the amplitude of spanning fluctuations. In strips at fixed $\sigma$, $\phi_{0,\mathrm{span}}^{2D}\to1$ as $L\to\infty$ because empty transverse cuts block wrapping (Appendix~\ref{app:spanning-strip}).

\begin{figure}[t]
\centering
\includegraphics[width=\columnwidth]{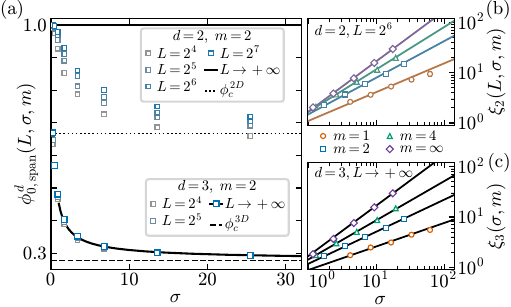}
\caption{Median spanning occupation and core half-width. (a) Median spanning occupation $\phi_{0,\mathrm{span}}^d$ for Gaussian confinement ($m=2$). The curved line fits the infinite-area layer medians to a power law plus the bulk threshold $\phi_c^{3D}$. (b) Finite-strip half-width $\xi_2(\sigma,L,m)$ at $L=64$. (c) Infinite-area layer half-width $\xi_3(\sigma,m)$. Points in (b,c) follow from the full occupation profiles using the occupation drop $\delta\phi$ in Eq.~\eqref{eq:xi-inverse-profile} (Appendices~\ref{app:occupation-matching} and~\ref{app:threshold-shift-collapse}). The fits in (b,c) use the predicted exponent $m\nu_d/(1+m\nu_d)$ and adjust only the amplitude for each profile. Standard errors are smaller than the markers.}
\label{fig:scaling-transition}
\end{figure}

\paragraph{Emergent confinement.---}
{We now examine how transverse confinement controls the onset of lateral connectivity and selects the length governing dimensional crossover.}

In Fig.~\ref{fig:scaling-transition}(a), $\phi_{0,\mathrm{span}}^d$ decreases as the Gaussian trap ($m=2$) broadens, from the projected threshold $\phi_c^{d-1}(L)$ toward the bulk value $\phi_c^d$. We hypothesize that this crossover reflects the growth of a central core that supports locally $d$-dimensional connectivity. Its half-width $\xi_d$ is set by the occupation drop from the peak to the reference level,
\begin{equation}
\delta\phi=\phi_{0,\mathrm{span}}^d-\phi_{\rm span}^d(\xi_d).
\label{eq:xi-inverse-profile}
\end{equation}
By analogy with Eq.~\eqref{eq:homogeneous-finite-size-scaling}, we assume $\xi_d$ to scale with the bulk correlation length at spanning, $\sim\delta\phi^{-\nu_d}$, where $\delta\phi$ measures the excess above the bulk threshold. For finite $m$ and $1\ll\xi_d\ll\sigma$, Eq.~\eqref{eq:occupation-near-center} gives $\delta\phi\sim(\xi_d/\sigma)^m$. Combining these relations yields
\begin{equation}
\delta\phi\sim\sigma^{-m/(1+m\nu_d)},
\qquad
\xi_d\sim\sigma^{m\nu_d/(1+m\nu_d)}.
\label{eq:crossover-scaling}
\end{equation}
For $m=1$, this scaling recovers the critical front-width exponent of linear gradient percolation in two and three dimensions \cite{SapovalRossoGouyet1985,RossoGouyetSapoval1986,GouyetRossoSapoval1988}. Its dependence on $m$ agrees with the extension to nonlinear occupation profiles in two dimensions \cite{GastnerOborny2012}. Here the critical region is selected by lateral spanning across a transversely localized profile, and its width governs the dimensional crossover of the connected clusters.

For finite $m$, we compare the half-width obtained from the full occupation profile (Appendix~\ref{app:occupation-matching}) with the length inferred from $(\delta\phi)^{-\nu_d}$ up to a multiplicative factor. Both estimates grow faster with $\sigma$ for flatter profiles, as predicted by Eq.~\eqref{eq:crossover-scaling}. Figure~\ref{fig:scaling-transition}(b,c) shows the widths obtained directly from the profiles.

In strips ($d=2$), we take $\phi_{\rm span}^{2D}(\xi_2)$ to be the offset fitted at fixed $L$ using the predicted power of $\sigma$ (Appendix~\ref{app:threshold-shift-collapse}). The comparison thus checks the consistency of the strip construction. As $L\to\infty$ at fixed $(\sigma,m)$, $\phi_{0,\mathrm{span}}^{2D}\to1$ in strips, while $\phi_{0,\mathrm{span}}^{3D}$ approaches a genuine critical threshold in layers [Fig.~\ref{fig:scaling-transition}(a)]. For the infinite-area layer, $\phi_{\rm span}^{3D}(\xi_3)=\phi_c^{3D}$, so $\delta\phi$ is exactly the excess above the bulk threshold. The locally supercritical core then has an $L$-independent half-width $\xi_3(\sigma,m)$, which sets the crossover variable $x=L/\xi_3$ below.

To account for the confinement dependence of the spanning probabilities in Fig.~\ref{fig:wrapping-collapse}(b), we combine finite-size scaling at two successive length scales. Within a core-sized region, three-dimensional occupation fluctuations scale as $\xi_3^{-1/\nu_3}$ according to Eq.~\eqref{eq:homogeneous-finite-size-scaling}. For $L\gg\xi_3$, these regions form an effectively two-dimensional system of lateral size $L/(2\xi_3)$, further reducing the fluctuations by a factor $(L/(2\xi_3))^{-1/\nu_2}$. This yields the scaling variable
\begin{equation}
\xi_3^{1/\nu_3}
\left(\frac{L}{2\xi_3}\right)^{1/\nu_2}
\left[\phi_0^{3D}-\phi_{0,\mathrm{span}}^{3D}\right].
\label{eq:wrapping-crossover}
\end{equation}
The collapse in Fig.~\ref{fig:wrapping-collapse}(c) for $\xi_3\ll L$ supports this dimensional matching without needing an adjustable confinement-dependent factor.

\paragraph{Mass and extent of critical clusters ($d=3$).---}
The spanning-probability collapse probes the regime $\xi_3\ll L$. We now examine how cluster geometry changes as $L$ crosses the transverse scale. At the finite-$L$ spanning occupation, we measure the mean mass of the largest cluster, $S_c\equiv\langle S_{\max}\rangle_c$. We compare $L$ with the core thickness $2\xi_3$ determined at the infinite-area layer threshold. This choice keeps $x=L/\xi_3$ well defined even when the finite-$L$ peak occupation lies below $\phi_c^{3D}$.

\begin{figure}[t]
\centering
\includegraphics[width=\columnwidth]{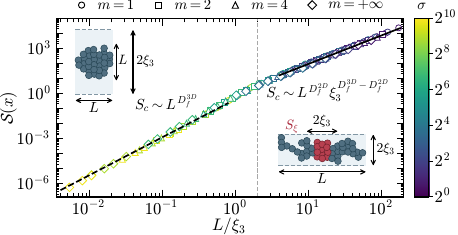}
\caption{Rescaled largest-cluster mass $\mathcal S(x)=S_c/S_\xi$ at lateral spanning, with $x=L/\xi_3$. Symbols indicate $m$ and color indicates $\sigma$. Solid and dashed guides show the limiting powers in Eq.~\eqref{eq:mass-crossover}. The vertical line marks $L=2\xi_3$. Sketches illustrate the spanning-cluster geometry, with dashed boundaries delimiting the core and red particles representing a blob of mass $S_\xi$. Error bars denote one standard error.}
\label{fig:collapse}
\end{figure}

{For $L\ll\xi_3$, we expect a locally isotropic spanning cluster of extent $L$ in all directions. As $L$ reaches $\xi_3$, the characteristic mass $S_\xi=\xi_3^{D_f^{3D}}$ marks the crossover from locally three-dimensional to effectively two-dimensional cluster geometry. For $L\gg\xi_3$, the spanning cluster can be viewed as a two-dimensional fractal assembly of three-dimensional blobs of mass $S_\xi$, analogous to the blob picture of slit-confined polymers \cite{DaoudDeGennes1977}. Its mass should therefore scale as $S_\xi(L/\xi_3)^{D_f^{2D}}$. These arguments predict}
\begin{equation}
S_c\sim
\begin{cases}
L^{D_f^{3D}}, & x\ll1,\\
(L/\xi_3)^{D_f^{2D}}\xi_3^{D_f^{3D}}, & x\gg1.
\end{cases}
\label{eq:mass-crossover}
\end{equation}
{Figure~\ref{fig:collapse} tests both predictions across different confinement widths and profile shapes. The rescaled masses $\mathcal S(x)=S_c/S_\xi$ collapse onto a common curve that follows the two predicted powers, with a crossover near $L\simeq2\xi_3$. This collapse supports the predicted dependence on both $L$ and $\xi_3$, over a noticeably large range.}

In Appendix~\ref{app:finite-size-flow}, we extends this analysis to threshold fluctuations and susceptibility, and find identical conclusions for their respective exponents.

\begin{figure}[t]
\centering
\includegraphics[width=\columnwidth]{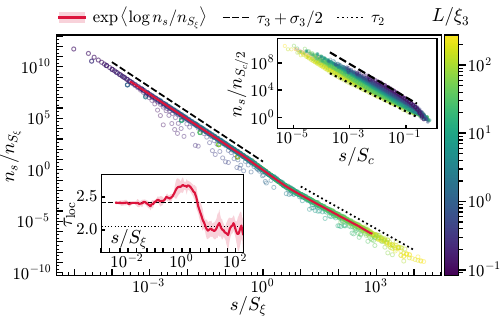}
\caption{Cluster distributions for Gaussian confinement ($m=2$). Colors indicate $L/\xi_3$, and guides show $\tau_3+\sigma_3/2$ and $\tau_2$ (dashed and dotted). Insets show the local slope $\tau_{\rm loc}$ and the cutoff collapse $n_s/n_{S_c/2}$ versus $s/S_c$. Statistics and normalization are detailed in Appendix~\ref{app:cluster-distributions}.}
\label{fig:histogram-master}
\end{figure}

\paragraph{Cluster-distribution crossover ($d=3$).---}
We now examine how the characteristic masses $S_\xi$ and $S_c$ organize the full cluster-size distribution. We measure $n_s$, the mean number of nonwrapping clusters per unit lateral area and unit mass interval, integrated over $z$ (Appendix~\ref{app:cluster-distributions}). Spatial gradients can modify cluster-size exponents through transverse integration \cite{Manna2022,lambrou2026percolation}. Here, the additional dimensional crossover introduces a second characteristic mass. For $L\ll\xi_3$, $S_c\ll S_\xi$ and the finite-size cutoff obscures the crossover, while for $L\gg\xi_3$, the interval $S_\xi\ll s\ll S_c$ supports effective two-dimensional scaling. These considerations motivate the two-scale form,
\begin{equation}
\frac{n_s}{n_{S_\xi}}
=\mathcal N\!\left(\frac{s}{S_\xi},\frac{S_\xi}{S_c}\right).
\label{eq:histogram-double-scaling}
\end{equation}

Figure~\ref{fig:histogram-master} tests this prediction for Gaussian confinement ($m=2$) using Eq.~\eqref{eq:mass-crossover} with unit prefactors. Despite the diversity of the original distributions, rescaling by $S_\xi$ produces a common crossover curve extending over several decades, with similar results for other $m$. The local exponent evolves from the profile-integrated value $\tau_3+\sigma_3/m$ toward the two-dimensional value $\tau_2$ when $S_\xi\ll s\ll S_c$. The intermediate maximum depends on the profile shape and may reflect contributions from locally linear occupation gradients (Appendix~\ref{app:cluster-distributions}). The independent collapse of the terminal decay upon rescaling by $S_c$ (upper inset) further supports the two-scale description. The occupation profile thus governs cluster statistics from local three-dimensional connectivity to macroscopic lateral spanning.
% \AD{Connexion plus smooth avec conclusion}
% \SL{Done!}
\paragraph{Conclusion and outlook.---}
In graded materials, the thickness of the region supporting macroscopic connectivity emerges collectively and can differ substantially from the width imposed by the external field or processing history. Measuring $\phi^d(z)$ alongside direction-resolved connectivity could relate this emergent length to the spatial extent of electrical transport or mechanical deformation. Extending the approach to $(1+2)$-dimensional geometries with radial confinement would probe the crossover toward effectively one-dimensional connectivity, with potential implications for axial resistivity in composite filaments \cite{QuEtAl2020} and stress transmission along granular force chains \cite{KrishnarajNott2020}. More generally, soft confinement near embedded manifolds of different dimensions could reveal how curvature and topology influence connectivity, transport, and mechanical response, using shaped optical traps and curved fluid interfaces as experimental platforms \cite{RodrigoAnguloAlieva2018,IrvineVitelliChaikin2010}. Confined systems of interacting particles offer further applications, including rigidity transitions in deformable grains \cite{PoinclouxTakeuchi2024,TsaiChou2020} and the formation of load-bearing networks in granular materials \cite{ToLai2002,BandiRiveraKrzakalaEcke2013,IlievWittelHerrmann2021}. Spallation, an extreme limit of inertially driven ductile fracture, may offer particularly favorable conditions for observing these scaling laws owing to its planar damage localization. Assessing percolation exponents in measured void distributions \cite{QiEtAl2014,JonesEtAl2018} will require a finer characterization of their connectivity, combining quantitative fractography with large-scale simulations to relate damage to fracture-surface formation \cite{Tonks1994,StrachanCaginGoddard2001,ThouenonDuboisEtAl2026}.
%\FW{Une autre catégorie de problème qui donne lieu à un crossover dimensionnel est celui de la percolation anisotrope~\cite{sanchis2017dimensional}, et qui peut servir de modèle pour la percolation d'objets alignés grands dans une direction, du type des composites ou nanomatériaux~\cite{otten2011connectivity}. Dans ce problème, la distribution angulaire joue le rôle de notre profile. Une autre piste de recherche théorique est le problème du crossover dimensionnel  d'objets de grande taille dans une couche d'épaisseur finie, exemple~: \cite{hilario2015cylinders}. À cause des corrélations à grande échelle, les exposants de percolation  peuvent être non-standards~\cite{weinrib1983critical}. Est-il possible de passer d'une classe de percolation non-universelle à une autre universelle.}
\begin{acknowledgments}
The authors thank Samuel Poincloux and Mahesh M. Bandi for insightful discussions on particle jamming and nonuniform thin films, and Jérôme Garnier-Brun, Martin Courtois, and Valentin Nourry for valuable discussions and comments on the manuscript.
\end{acknowledgments}
\bibliography{references}
\clearpage
\appendix

\section{End Matter}
\refstepcounter{endmattersection}
\paragraph{Appendix A: Bulk thresholds and critical exponents. ---}
\label{app:bulk-constants}

Table~\ref{tab:bulk-thresholds-fisher} collects the bulk constants used in the scaling analysis.  The thresholds in $d=2$ and $d=3$ are given as occupied fractions for mutually overlapping aligned hypercubes \cite{BakerPaulSreenivasanStanley2002}.  The $d=1$ entries are exact \cite{StaufferJayaprakash1978}, as are the $d=2$ exponents \cite{SmirnovWerner2001}.  For $d=3$ we use $1/\nu_3=1.1410(15)$ and $\beta_3/\nu_3=0.47705(15)$ \cite{WangZhouZhangGaroniDeng2013}. The cluster-size exponent $\sigma_d$ is distinct from the trap width $\sigma$. Other entries follow from $D_f^d=d-\beta_d/\nu_d$, $\gamma_d/\nu_d=d-2\beta_d/\nu_d$, $\sigma_d=1/(\nu_dD_f^d)$, and $\tau_d=1+d/D_f^d$.\\

\begin{table}[h]
\caption{Bulk constants used in the main text.  The $d=1$ threshold is limiting: aligned segments do not percolate at finite intensity.}
\label{tab:bulk-thresholds-fisher}
\begin{ruledtabular}
\begin{tabular}{lccc}
 & $d=1$ & $d=2$ & $d=3$ \\
\colrule
$\phi_c^d$       & $1$ & $0.6666(4)$ & $0.2773(2)$ \\
$\nu_d$          & $1$ & $4/3$       & $0.8764(12)$ \\
$D_f^d$          & $1$ & $91/48$     & $2.52295(15)$ \\
$\gamma_d/\nu_d$ & $1$ & $43/24$     & $2.0459(3)$ \\
$\sigma_d$       & $1$ & $36/91$     & $0.4522(6)$ \\
$\tau_d$         & $2$ & $187/91$    & $2.1891(1)$ \\
\end{tabular}
\end{ruledtabular}
\end{table}

\begin{figure}[t]
\centering
\includegraphics[width=\linewidth]{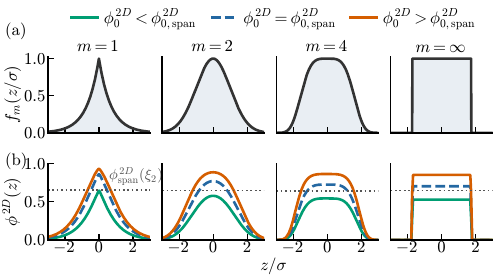}
\caption{(a) Variance-matched center-density profiles $f_m(z/\sigma)$. (b) Corresponding strip occupation profiles $\phi^{2D}(z)$ below, at, and above median spanning. Dotted lines indicate the fitted crossing levels $\phi_{\rm span}^{2D}(\xi_2)$.}
\label{fig:appendix-profile-curves}
\end{figure}

\refstepcounter{endmattersection}
\paragraph{Appendix B: Occupation profile and core width. ---}
\label{app:occupation-matching}
Figure~\ref{fig:appendix-profile-curves} illustrates the mapping from center density to occupation given by Eq.~\eqref{eq:eta-convolution}.

For finite $m$ and $a\ll |z|\ll\sigma$, the near-peak expansion gives
\begin{equation}
\phi_0^d-\phi^d(z)\simeq
-b_m(1-\phi_0^d)\ln(1-\phi_0^d)\left|\frac{z}{\sigma}\right|^m.
\label{eq:occupation-near-center-prefactor}
\end{equation}
The prefactor tends to a finite, nonzero value as $\phi_0^d\to\phi_c^d$.

Eliminating $\lambda_0$ between Eqs.~\eqref{eq:eta-convolution} and~\eqref{eq:xi-inverse-profile} gives the numerical core-width condition
\begin{equation}
\frac{\displaystyle\int_{\xi_d-a/2}^{\xi_d+a/2} f_m(z/\sigma)\,\mathrm dz}
     {\displaystyle\int_{-a/2}^{a/2} f_m(z/\sigma)\,\mathrm dz}
=
\frac{\ln[1-\phi_{0,\mathrm{span}}^d+\delta\phi]}
     {\ln[1-\phi_{0,\mathrm{span}}^d]}.
\label{eq:xi-integral}
\end{equation}
We determine $\delta\phi$ in Appendix~\ref{app:threshold-shift-collapse}. In the uniform-slab limit, $\xi_d/\sigma\simeq1.70$ is close to the geometric ratio $\sqrt{3}$.

\refstepcounter{endmattersection}
\paragraph{Appendix C: Strip limit. ---}
\label{app:spanning-strip}
For the strip, let $\Lambda=\int\lambda(z)\,\mathrm dz$ be the center intensity per unit lateral length.  Each of {$n=\lfloor L\rfloor$} disjoint unit-width bins along the lateral direction, each spanning the full transverse coordinate is empty with probability {$e^{-\Lambda}$}; hence
\begin{equation}
P_{\rm span}^{2D}(L)\leq({1-e^{-\Lambda}})^n.
\label{eq:appendix-strip-bound}
\end{equation}
At fixed confinement and finite intensity this bound vanishes as $L\to\infty$; maintaining a fixed spanning probability requires at least {$\Lambda\gtrsim\ln(L)$}.  The strip threshold therefore has no nontrivial thermodynamic limit below complete central coverage.\\

\refstepcounter{endmattersection}

\paragraph{Appendix D: Threshold fits for the core widths. ---}
\label{app:threshold-shift-collapse}

\begin{figure}[b]
\centering
\includegraphics[width=\columnwidth]{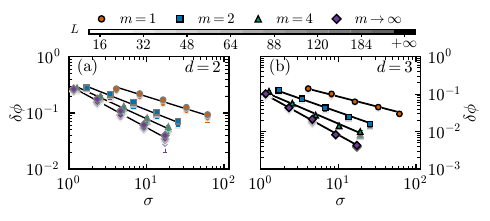}
\caption{Occupation drop $\delta\phi=\phi^d_{\mathrm{span}}(0)-\phi^d_{\mathrm{span}}(\xi_d)$ versus confinement width $\sigma$ for (a) $(1+1)$-dimensional strips and (b) $(2+1)$-dimensional layers. The reference is the fitted offset in (a) and $\phi_c^{3D}$ for all $L$ in (b). Marker outlines indicate $L$. Solid lines show fixed-exponent fits at $L=128$ in (a) and $L\to\infty$ in (b).}
\label{fig:endmatter-threshold-shifts}
\end{figure}

For finite $m$, we compare the widths from Eq.~\eqref{eq:xi-integral} with $(\delta\phi)^{-\nu_d}$ using the measured occupations and the same crossing level in both estimates.

\begin{itemize}
    \item \textit{Strips [Fig.~\ref{fig:endmatter-threshold-shifts}(a)].} At fixed $(L,m)$, we fit $\phi_{0,\mathrm{span}}^{2D}$ linearly in $\sigma^{-m/(1+m\nu_2)}$ ($\sigma^{-1/\nu_2}$ for the uniform slab). Subtracting the fitted intercept $\phi_c^{2D}(L,m)$ gives $\delta\phi$. We use the four broadest widths here and all five in Fig.~\ref{fig:scaling-transition}(b). Bulk matching assumes $\xi_2\ll L$ and $|\phi_c^{2D}(L,m)-\phi_c^{2D}|\ll\delta\phi$.
    \item \textit{Layers [Fig.~\ref{fig:endmatter-threshold-shifts}(b)].} At fixed $(\sigma,m)$, we extrapolate $\phi_{0,\mathrm{span}}^{3D}$ linearly in $L^{-1/\nu_2}$ using three sizes [Fig.~\ref{fig:wrapping-collapse}]. Subtracting the bulk threshold from the intercept gives $\delta\phi=\phi_{0,\mathrm{span}}^{3D}(\sigma,\infty,m)-\phi_c^{3D}$.

\end{itemize}

\refstepcounter{endmattersection}
\paragraph{Appendix E: Cluster distributions from stretched-exponential profiles.---}
\label{app:cluster-distributions}
The local cluster density $n_s(z)$ per unit volume and unit mass interval follows the three-dimensional scaling form
\begin{equation}
\begin{aligned}
n_s(z)&\sim s^{-\tau_3}
\mathcal F_\pm\!\left(s|\phi_{\rm span}^{3D}(z)-\phi_c^{3D}|^{1/\sigma_3}\right),\\
n_s&=\int n_s(z)\,\mathrm dz,
\end{aligned}
\label{eq:appendix-local-cluster-scaling}
\end{equation}
where $\mathcal F_\pm$ denote the scaling functions above and below the bulk threshold.

\begin{figure}[b]
\centering
\includegraphics[width=\columnwidth]{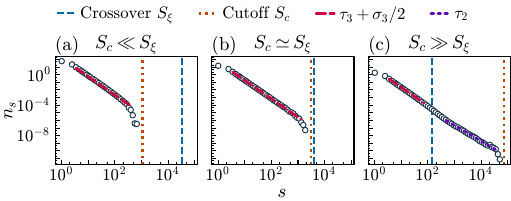}
\caption{Gaussian cluster distributions for $(\sigma,L)\simeq$ (a) $(435,16)$, (b) $(109,24)$ and (c) $(13.6,192)$, with $S_c/S_\xi\simeq0.032$, $0.78$ and $511$, respectively. Vertical lines mark $S_\xi$ and $S_c$. Lines show the theoretical powers with fitted amplitudes. The two-dimensional fit appears in (c).}
\label{fig:gaussian-raw-histograms}
\end{figure}

The dominant contribution comes from heights where $|\phi_{\rm span}^{3D}(z)-\phi_c^{3D}|\lesssim s^{-\sigma_3}$. For $s\ll S_\xi$, the central occupation excess at the infinite-area layer threshold can be neglected. Using Eq.~\eqref{eq:occupation-near-center}, we obtain
\begin{equation}
\begin{aligned}
n_s&\sim s^{-\tau_3}\int
\mathcal F_-\!\left(s|z/\sigma|^{m/\sigma_3}\right)\,\mathrm dz\\
&\sim \sigma s^{-(\tau_3+\sigma_3/m)}
\int_{-\infty}^{\infty}
\mathcal F_-(|u|^{m/\sigma_3})\,\mathrm du,
\end{aligned}
\end{equation}
where $u=(z/\sigma)s^{\sigma_3/m}$, up to a mass-independent factor. The integral is independent of $s$ within the range of validity of the near-center expansion.

{Near the boundaries of the supercritical core, the occupation profile can be locally linear. Applying the same integration to a linear variation gives $n_s\sim s^{-(\tau_3+\sigma_3)}$, as for $m=1$. The relative contributions from the maximum and the flanks depend on the profile, and may account for the intermediate maximum of the local exponent; its height need not reach this linear-gradient value.}

{Let $M_k=\langle\hat M_k\rangle$ denote the ensemble-averaged moments, with $\hat M_k=\sum_{s}s^k$. At the finite-$L$ median, the susceptibility is $\chi_c=M_2/M_1$. With $M_1\sim L^2\sigma$, integrating $s^2n_s$ up to $S_\xi$ and dividing by $M_1/L^2$ gives}
\begin{equation}
\chi_c\sim S_\xi^{3-\tau_3-\sigma_3/m}
\sim\xi_3^{\gamma_3/\nu_3-1/(m\nu_3)}.
\label{eq:susceptibility-profile-scaling}
\end{equation}
Figure~\ref{fig:gaussian-raw-histograms} shows how the separation of scales controls the observable power laws. In (a) the distribution falls off below $S_\xi$, and in (b) the cutoff overlaps the crossover. Only (c) resolves a range $S_\xi\ll s\ll S_c$ over which lateral growth gives $n_s\sim s^{-\tau_2}$. When the data do not bracket $S_\xi$, we estimate $n_{S_\xi}$ by matching the relevant asymptote to the directly normalized curves. The red curve in Fig.~\ref{fig:histogram-master} is the geometric mean of the rescaled distributions. Shading gives one standard deviation in log space for the main curve and one standard deviation for the local slope $\tau_{\rm loc}=-\mathrm d\ln n_s/\mathrm d\ln s$. For the cutoff collapse, we normalize by $n_{S_c/2}$ obtained by log--log interpolation or, when necessary, extrapolation of the large-mass tail. Filled and open markers distinguish the two procedures. The shaded band indicates the spread across histograms.

\begin{figure}[b]
\centering
\includegraphics[width=\columnwidth]{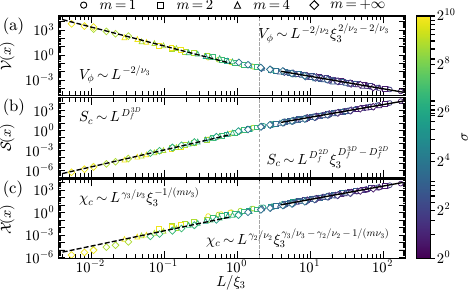}
\caption{Finite-size scaling against $L/\xi_3$ of (a) direct first-wrapping variance, (b) largest-cluster mass and (c) nonwrapping-cluster susceptibility. Symbols and colors follow Fig.~\ref{fig:collapse}. Solid and dashed lines indicate effective two-dimensional and bulk three-dimensional powers. Error bars denote one standard error.}
\label{fig:full-flow}
\end{figure}

\refstepcounter{endmattersection}
\paragraph{Appendix F: Critical finite-size flow in layers.---}
\label{app:finite-size-flow}
Figure~\ref{fig:full-flow} compares the variance of first-wrapping occupations $V_\phi=\operatorname{Var}[\hat\phi_{0,\mathrm{span}}^{3D}]$ with the largest-cluster mass and susceptibility $\chi_c$ at the finite-$L$ median. We use $x=L/\xi_3$ and
\begin{equation}
\begin{aligned}
\mathcal V(x)&=V_\phi\,\xi_3^{2/\nu_3},\\
\mathcal S(x)&=S_c\,\xi_3^{-D_f^{3D}},\\
\mathcal X(x)&=\chi_c\,\xi_3^{-[\gamma_3/\nu_3-1/(m\nu_3)]}.
\end{aligned}
\label{eq:finite-size-flow}
\end{equation}

{The susceptibility normalization follows from Eq.~\eqref{eq:susceptibility-profile-scaling}. For $x\gg1$, the expected powers are $-2/\nu_2$, $D_f^{2D}$ and $\gamma_2/\nu_2$, respectively. For $x\ll1$, the mass recovers its three-dimensional power, while first-spanning fluctuations can reflect competition between transverse regions. Profile integration may also affect the susceptibility in this regime.}
Panel (a) uses the direct first-wrapping variances from 300 realizations per configuration, avoiding censoring at low occupation.

\end{document}